\documentclass[11pt]{article}

\usepackage[margin=1.2in]{geometry}
\usepackage{graphicx}
\usepackage{amssymb}
\usepackage{amsmath}
\usepackage{url}
\usepackage{orcidlink}
\usepackage{hyperref}
\providecommand{\doi}[1]{\href{https://doi.org/#1}{doi:#1}}
\allowdisplaybreaks

\title{\large\bf Gravitational Baryogenesis from GUP-Modified Thermodynamics \\ in the Early Universe}
\author{\normalsize\sc Surendra Kumar Gour\,\orcidlink{0009-0007-2432-720X}\thanks{\tt s.gour@iitg.ac.in} \ and Malay K. Nandy\,\orcidlink{0000-0002-2640-0497}\thanks{\tt mknandy@iitg.ac.in \rm (Corresponding Author)}\\
{\small\em Department of Physics, Indian Institute of Technology Guwahati, Guwahati 781 039, India}}
\date{\small (30 December 2026)}

\begin{document}
\maketitle
\begin{abstract}
Gravitational baryogenesis generates  matter-antimatter asymmetry through a derivative coupling between the Ricci scalar $R$ and the baryon current. It is ineffective in an ideal radiation-dominated universe, where the trace of the stress tensor, and hence $\dot R$, vanishes. We show that quantum gravity effects, implemented through the Generalized Uncertainty Principle (GUP), rectifies this issue. Treating the GUP parameter $\beta=\beta_0/M_P^2$ perturbatively, we obtain the leading corrections to the net baryon number density, photon number density, and the energy density and pressure of the primordial cosmic fluid composed of the Standard Model particles. The leading GUP-corrections ($\sim \beta T^2$) drive the equation-of-state parameter away from its ideal value, $w=1/3$. The resulting Ricci scalar scales as $R\propto\beta T^6$, leading to a baryon asymmetry proportional to $\beta T_D^7$. Including the entropy dilution between decoupling and the present epoch, the observed baryon-to-photon ratio is reproduced for $\beta_0\simeq10^{2}$ with the decoupling temperature $T_D=5\times10^{15}\,\mathrm{GeV}$ and the cutoff mass scale $M_*=5\times10^{16}\,\mathrm{GeV}$. The corresponding expansion parameter $\beta T_D^2\simeq4.5\times10^{-4} \ll 1$ lies well within the perturbative regime. Moreover, there exists a range of $T_D$ and $M_*$ for which the observed asymmetry can be consistently represented while the perturbative expansion remains reliable and $T_D$ respects the reheating limit. 

\end{abstract}

\pagebreak

\tableofcontents

\section{Introduction}
The visible universe contains far more matter than antimatter. The asymmetry is quantified by the baryon-to-photon ratio $\eta_0\simeq6.1\times10^{-10}$, determined independently from primordial nucleosynthesis~\cite{Cyburt-2016,PDG-2024} and from the anisotropies of the cosmic microwave background~\cite{Planck-2018-VI}. Sakharov showed that its dynamical generation requires baryon-number violation, violation of C and CP, and a departure from thermal equilibrium~\cite{Sakharov-1967}. The Standard Model does not meet these requirements with sufficient strength, which has motivated many mechanisms beyond it, including electroweak baryogenesis~\cite{Kuzmin-1985,Riotto-1999}, leptogenesis~\cite{Fukugita-1986,Davidson-2008} and the Affleck--Dine mechanism~\cite{Affleck-1985,Dine-2003}.

An expanding universe offers a further possibility. A background that evolves in time can break CPT dynamically, so that an asymmetry is produced even in thermal equilibrium~\cite{Cohen-1987}. Gravitational baryogenesis~\cite{Davoudiasl-2004} realises this idea through the interaction
\begin{equation}
S_{\rm int}=\frac{1}{M_*^2}\int d^4x\,\sqrt{-g}\,J^\mu\partial_\mu R,
\label{eq-int}
\end{equation}
which couples the baryon current $J^\mu$ to the gradient of the Ricci scalar $R$, with $M_*$ the cutoff scale of the effective theory. In a homogeneous universe $J^\mu\partial_\mu R=n_B\dot R$, where $n_B=J^0$. Comparing the interaction with the baryonic free-energy term $\mu_b n_B$ identifies the effective chemical potential
\begin{equation}
\mu_b=\frac{\dot R}{M_*^2}
\label{eq-mu}
\end{equation}
(with the opposite value for antibaryons). The asymmetry present when the baryon-number-violating interactions decouple, at temperature $T_D$, is then frozen in.

The difficulty is that $R$ is proportional to the trace $(\rho-3P)$ of the stress tensor. For ideal radiation the equation-of-state parameter is $w=P/\rho=1/3$, so $R$ and $\dot R$ vanish. A non-zero $\dot R$ must come from a departure from ideal radiation, such as the trace anomaly of interacting gauge theories or a massive component~\cite{Davoudiasl-2004}, or from a modification of the gravitational dynamics~\cite{Li-2004,Lambiase-2006,Ramos-2017}.

Here we examine a source of such a departure that originates in quantum gravity. String theory, black-hole thought experiments and other approaches indicate that there is a minimal measurable length~\cite{Amati-1989,Maggiore-1993,Garay-1995,Scardigli-1999}. It is commonly described by the Generalized Uncertainty Principle (GUP),
\begin{equation}
\Delta x\,\Delta p_x\geq\frac{\hbar}{2}\left[1+\beta(\Delta p_x)^2\right],
\label{eq-gup}
\end{equation}
which follows from the deformed commutator $[\hat x_i,\hat p_j]=i\hbar\,\delta_{ij}(1+\beta\hat{\mathbf p}^2)$~\cite{Kempf-1995}, where $\beta=\beta_0/M_P^2$, $\beta_0$ is a dimensionless parameter and $M_P$ is the reduced Planck mass. The deformation changes the invariant phase-space measure according to~\cite{Chang-2002}
\begin{equation}
d^3x\,d^3p\;\longrightarrow\;\frac{d^3x\,d^3p}{(1+\beta p^2)^3},
\label{eq-measure}
\end{equation}
which suppresses the number of states at high momentum. The thermodynamics of the primordial plasma is modified accordingly. The measure introduces the dimensionful scale $\beta^{-1/2}$, so that the radiation is no longer scale invariant and $(\rho-3P)$ need not vanish. Upper bounds on $\beta_0$ from laboratory and astrophysical considerations are reviewed in Refs.~\cite{Das-2008, Bawaj-2015, Neves-2019, Lambiase-2018, Okcu-2021}. Our cosmological consideration based on the observed baryon asymmetry in the universe yields $\beta_0\sim 10^2$, which is much lower than the suggested upper bounds.

The GUP has been applied to gravitational baryogenesis in earlier studies. In Refs.~\cite{Das-2022,Feng-2022,Luo-2023} it enters mainly through corrections to the cosmological dynamics, motivated by the holographic principle. The route followed here is different: Einstein's equations are left unchanged, and the departure from $w=1/3$ arises from the statistical thermodynamics of the cosmic fluid itself.

In a companion study~\cite{Gour-2026} we analysed this thermodynamic route in the regime $\beta T^2\gg1$, where an expansion about $\beta=0$ is not justified. The momentum integrals were evaluated as asymptotic series in $a=1/(T\sqrt\beta)$ using Mellin-transform techniques. The present work is independent of that analysis and addresses the complementary regime $\beta T^2\ll1$. The expansion parameter is $\beta T^2=\beta_0T^2/M_P^2$, so the regime includes values $\beta_0\gg1$ provided $T\ll M_P/\sqrt{\beta_0}$. All results are consistent in accourdance with these limits.

The rest of the paper is organised as follows. Sections~\ref{sec-nb} and~\ref{sec-ng} give the statistical thermodynamic derivations for GUP-corrected baryon and photon number densities. Likewise, Sections~\ref{sec-rho} and~\ref{sec-P} derive the energy density and pressure of the cosmic fluid. Section~\ref{sec-BA} combines the results of the previous sections to obtain the baryon asymmetry and a consistent value of $\beta_0$. Finally, Section~\ref{sec-concl} concludes the paper with a discussion. We use units such that $\hbar=c=k_B=1$.

\section{Net Baryon Number Density}
\label{sec-nb}
The net baryon number density is the difference between the thermal densities of baryons and antibaryons, $n_B=n_b-n_{\bar b}$, evaluated with the GUP-modified phase-space measure~\eqref{eq-measure},
\begin{equation}
n_B=n_b-n_{\bar b}=\frac{g_b}{2\pi^2}\int_0^\infty\frac{p^2\,dp}{(1+\beta p^2)^3}\left[\frac{1}{e^{(E-\mu_b)/T}+1}-\frac{1}{e^{(E+\mu_b)/T}+1}\right],
\label{eq-nb1}
\end{equation}
where $g_b=36$ counts the baryonic degrees of freedom, $\mu_b$ is the chemical potential of the baryon species, and $T$ is the temperature. In the very early universe, when the Standard Model particles were ultra-relativistic, the baryon mass $m_b$ can be neglected, so that $E=\sqrt{p^2+m_b^2}\simeq p$.

Using the identity
\begin{equation}
\frac{1}{e^{(p-\mu_b)/T}+1}-\frac{1}{e^{(p+\mu_b)/T}+1}=\frac{\sinh\left(\frac{\mu_b}{T}\right)}{\cosh\left(\frac{p}{T}\right)+\cosh\left(\frac{\mu_b}{T}\right)},
\end{equation}
the net baryon density (\ref{eq-nb1}) can be written as 
\begin{equation}
n_B=\frac{g_b}{2\pi^2}\sinh\left(\frac{\mu_b}{T}\right)\int_0^\infty
\frac{p^2\,dp}{(1+\beta p^2)^3\left[\cosh\left(\frac{p}{T}\right)+\cosh\left(\frac{\mu_b}{T}\right)\right]}.
\end{equation}
Rewriting equation (\ref{eq-nb1}) in terms of dimensionless quantities $x=p/T$ and $\tilde\mu=\mu_b/T$, we have
\begin{equation}
n_B=\frac{g_bT^3}{2\pi^2}\,\sinh\tilde\mu\int_0^\infty\frac{x^2\,dx}{(1+\beta T^2x^2)^3\,(\cosh x+\cosh\tilde\mu)}.
\end{equation}

Since the baryon chemical potential is much smaller than the ambient temperature, $\tilde{\mu}=\frac{\mu_b}{T}\ll 1$.  Consequently, $\sinh\tilde{\mu}\simeq \tilde{\mu}$ and $\cosh\tilde{\mu}\simeq 1$.  Using $1+\cosh x=2\cosh^2(x/2)$, we get
\begin{equation}
n_B \simeq \frac{g_b\mu_bT^2}{4\pi^2}\int_0^\infty\frac{x^2\,dx}{(1+\beta T^2x^2)^3 \cosh^2(x/2)},
\end{equation}
to leading order in $\tilde{\mu}$.

We consider the perturbative (Weak-GUP) regime $\beta T^2 \ll 1$, and expand the GUP factor as
\begin{equation}
\frac{1}{(1+\beta T^2 x^2)^3} \simeq 1-3\beta T^2x^2+\ldots,
\label{eq-exp}
\end{equation}
leading to
\begin{equation}
n_B\simeq\frac{g_b\mu_bT^2}{4\pi^2}\left[\int_0^\infty\frac{x^2\,dx}{\cosh^2(x/2)}-3\beta T^2\int_0^\infty\frac{x^4\,dx}{\cosh^2(x/2)}\right].
\label{eq-nb2}
\end{equation}
Using the standard integrals 
\begin{equation}
\int_0^\infty\frac{x^2\,dx}{\cosh^2(x/2)}=\frac{2\pi^2}{3}, \quad \text{and} \quad \int_0^\infty
\frac{x^4\,dx}{\cosh^2(x/2)}=\frac{14\pi^4}{15},
\end{equation}
we finally obtain from (\ref{eq-nb2}), the net baryon number density as
\begin{equation}
n_B\simeq\frac{g_b\,\mu_bT^2}{6}\left(1-\frac{21\pi^2}{5}\,\beta T^2+\cdots\right).
\label{eq-baryon}
\end{equation}

The first term is the standard contribution to the net baryon number density. The second term represents GUP correction which is controlled by the dimensionless quantity $\beta T^2$. For $\beta>0$, the phase-space suppression in the high-momentum regime reduces the net baryon density which can be significant at high temperatures.

\section{Photon Number Density}
\label{sec-ng}

We now consider the primordial photon gas in thermal equilibrium at temperature $T$. Since photons have two polarisation states and zero chemical potential, we obtain the photon number density, with the GUP phase-space measure (\ref{eq-measure}), from the integral
\begin{equation}
n_\gamma=\frac{1}{\pi^2}\int_0^\infty\frac{p^2\,dp}{(1+\beta p^2)^3(e^{p/T}-1)}.
\end{equation}

With the dimensionless variable $x=\frac{p}{T}$, the photon number density can be written as
\begin{equation}
n_\gamma=\frac{T^3}{\pi^2}\int_0^\infty\frac{x^2\,dx}{(1+\beta T^2x^2)^3(e^x-1)}.
\label{eq-ng1}
\end{equation}

Expanding the GUP factor using (\ref{eq-exp}) and substituting into (\ref{eq-ng1}), the photon number density is given by
\begin{equation}
n_\gamma \simeq\frac{T^3}{\pi^2}\int_0^\infty\frac{x^2}{e^x-1}\,dx -\frac{3\beta T^5}{\pi^2}\int_0^\infty \frac{x^4}{e^x-1}\,dx + \cdots.
\label{eq-ng2}
\end{equation}

Using the standard Bose integrals
\begin{equation}
\int_0^\infty \frac{x^2}{e^x-1}\,dx=2\zeta(3) \quad \text{and} \quad \int_0^\infty\frac{x^4}{e^x-1}\,dx=24\zeta(5),
\end{equation}
we finally obtain from (\ref{eq-ng2}), the GUP-corrected photon number density as
\begin{equation}
n_\gamma\simeq\frac{2\zeta(3)}{\pi^2}T^3 \left[1-36\frac{\zeta(5)}{\zeta(3)}\beta T^2+ \cdots\right],
\label{eq-photon}
\end{equation}
in the lowest contributing order.

The negative sign of the correction term indicates that, for $\beta>0$, the GUP phase-space factor $(1+\beta p^2)^{-3}$ suppresses the photon number density relative to the standard result.

\section{Radiation Energy Density}
\label{sec-rho}

In the very early universe, all Standard Model fermions and bosons were ultrarelativistic, in thermal equilibrium at very high temperature $T$. In the GUP-modified phase space, with the invariant integration measure (\ref{eq-measure}), we obtain the radiation energy density of the primordial fluid from the fermionic and bosonic components (represented by subscripts $+$ and $-$, respectively), given by the integrals
\begin{equation}
\rho_\pm = \frac{g_\pm}{2\pi^2}\int_0^\infty\frac{p^3\,dp}{\left(1+\beta p^2\right)^3\left(e^{p/T} \pm 1\right)},
\label{eq-RED}
\end{equation}
where $g_\pm$ denotes the Standard Model fermionic and bosonic degrees of freedom. Using the dimensionless variable $x=\frac{p}{T}$, we rewrite (\ref{eq-RED}) as
\begin{equation}
\rho_\pm = \frac{g_\pm T^4}{2\pi^2}\int_0^\infty\frac{x^3\,dx}{\left(1+\beta T^2 x^2\right)^3\left(e^x \pm 1\right)}.
\label{eq-RED1}
\end{equation}

We consider the weak-GUP regime $\beta\, T^2 \ll 1 $, so that the GUP factor in (\ref{eq-RED1}) can be expanded as (\ref{eq-exp}), leading to
\begin{equation}
\rho_{\pm} = \frac{g_{\pm}T^4}{2\pi^2}\int_0^\infty \left(1 - 3\beta T^2 x^2 + \cdots\right)\frac{x^3\,dx}{e^x \pm 1}.
\label{eq-RED2}
\end{equation}
Using the standard results for the Bose-Einstein and Fermi-Dirac integrals in (\ref{eq-RED2}), that is
\begin{equation}
\int_0^\infty \frac{x^3\,dx}{e^x - 1} = \frac{8}{7}\int_0^\infty \frac{x^3\,dx}{e^x + 1} = \frac{\pi^4}{15}
\end{equation}
and 
\begin{equation}
\int_0^\infty \frac{x^5\,dx}{e^x - 1} = \frac{32}{31}\int_0^\infty \frac{x^5\,dx}{e^x + 1} = \frac{8\pi^6}{63},
\end{equation}
we obtain the GUP-corrected total radiation energy density 
\begin{equation}
\rho = \rho_- + \rho_+ = \frac{\pi^2}{30}T^4 \left[\left(g_- + \frac{7}{8}g_+\right) - \frac{40\pi^2}{7}\left(g_- + \frac{31}{32}g_+\right)\beta T^2 + \cdots \right],
\label{eq-rho}
\end{equation}

At primordial temperatures $T$, much above the electroweak scale, all Standard Model particles are ultrarelativistic, so that all bosonic and fermionic degrees of freedom contribute to radiation. Consequently, for the bosons (photon, gluons, electroweak gauge bosons and Higgs), $g_-=2+16+9+1=28$, and for the fermions (charged leptons, neutrinos and quarks),  $g_+=12+6+72=90$. Hence, we define the effective relativistic degrees of freedom $g_*$ and the GUP-weighted effective degeneracy $h_*$ as
\begin{equation}
g_*=g_-+\frac{7}{8}g_+= 106.75 \quad \text{and} \quad h_*=g_-+\frac{31}{32}g_+= 115.19.
\label{eq-gh}
\end{equation}

\section{Radiation Pressure}
\label{sec-P}

The individual pressures of the fermionic ($+$) and bosonic ($-$) components of the primordial fluid follow from the grand partition functions  $\mathcal Z_\pm$, defined by \cite{Landau-1980}
\begin{equation}
P_\pm=\frac{T}{V}\ln\mathcal Z_\pm=\pm\frac{g_\pm T}{2\pi^2}\int_0^\infty\frac{p^2\,dp}{(1+\beta p^2)^3}\,\ln\!\left(1\pm e^{-p/T}\right),
\label{eq-RP}
\end{equation}
where the GUP factor accounts for the modification in the phase space measure (\ref{eq-measure}).

Substituting the dimensionless quantity $x = \frac{p}{T}$, and for small GUP corrections ($\beta T^2 \ll 1$), introducing the expansion for the modified phase-space factor given by (\ref{eq-exp}) into (\ref{eq-RP}), we obtain
\begin{equation}
P_\pm = \pm\frac{g_\pm T^4}{2\pi^2}\int_0^\infty \left(1 - 3\beta T^2 x^2 + \cdots\right) x^2 \ln\!\left(1\pm e^{-x}\right)dx.
\label{eq-Ppm-expanded}
\end{equation}

Using the standard Bose–Einstein and Fermi–Dirac integrals
\begin{align}
\int_0^\infty x^2\ln(1-e^{-x})\,dx&=-\frac{8}{7}\int_0^\infty x^2\ln(1+e^{-x})\,dx=-\frac{\pi^4}{45}
\end{align}
and
\begin{align}
\int_0^\infty x^4\ln(1-e^{-x})\,dx&=-\frac{32}{31}\int_0^\infty x^4\ln(1+e^{-x})\,dx=-\frac{8\pi^6}{315},
\end{align}
we evaluate the fermionic and  bosonic  contributions in (\ref{eq-Ppm-expanded}), and obtain
\begin{align}
P_+ = \frac{\pi^2}{90}\,g_+ T^4\left[ \frac{7}{8} - \frac{93\pi^2}{28}\,\beta T^2 + \cdots \right]
\end{align}
and
\begin{align}
P_- = \frac{\pi^2}{90}\,g_- T^4\left[ 1 - \frac{24\pi^2}{7}\,\beta T^2 + \cdots \right],
\end{align}
to first order in $\beta T^2$.

Consequently, the total pressure of the primordial fluid is obtained as
\begin{equation}
P=P_-+P_+=\frac{\pi^2}{90}\,T^4\left[g_*-\frac{24\pi^2}{7}\,h_*\,\beta T^2+\cdots\right],
\label{eq-P}
\end{equation}
where $g_*$ and $h_*$ are defined in equation (\ref{eq-gh}).

Thus, using equations (\ref{eq-rho}) and (\ref{eq-P}),  the equation-of-state parameter $w = P/\rho$ turns out to be
\begin{equation}
w = \frac{P}{\rho} \simeq \frac{1}{3}\left[ 1 - \frac{24\pi^2}{7}\frac{h_*}{g_*}\beta T^2 + \frac{5}{3}\left(\frac{24\pi^2}{7}\frac{h_*}{g_*}\beta T^2\right) + \cdots \right],
\end{equation}
which simplifies to
\begin{equation}
w = \frac{P}{\rho} \simeq \frac{1}{3} +\frac{16\pi^2}{21}\,\frac{h_*}{g_*}\,\beta T^2.
\label{eq-w}
\end{equation}

Importantly, this expression deviates from the standard radiation equation of state $w=1/3$ due to GUP-corrections to the radiation energy density and pressure. The temperature-dependent corrections, proportional to $\beta T^2$, occur as a consequence of suppression of high-momentum states in the phase space sampled by the fermionic and bosonic degrees of freedom.

\section{Baryon Asymmetry}
\label{sec-BA}

In a spatially flat Friedmann-Lema\^itre-Robertson-Walker (FLRW) universe \cite{Friedmann-1922, Lema-1927, Robertson-1936, Walker-1937, Barrow-2012}, the trace of Einstein's field equations relates the Ricci scalar $R$ to the trace of the energy-momentum tensor $T^\mu_\mu = -\rho + 3P$,
\begin{equation}
R = -\frac{1}{M_P^2} T^\mu_\mu = \frac{1}{M_P^2}(\rho - 3P).
\label{eq-Ricci-def}
\end{equation}

For the radiation equation of state in its standard form ($\rho = 3P$), the energy-momentum tensor is traceless ($T^\mu_\mu = 0$), so that the Ricci scalar vanishes identically ($R = 0$). However, upon considering GUP corrections that modify the high-momentum phase space, the equation-of-state departs from $w = 1/3$, generating a non-zero trace ($\rho - 3P \neq 0$), and therefore a non-vanishing Ricci scalar.

Substituting from equations (\ref{eq-rho}) and (\ref{eq-P}) in~\eqref{eq-Ricci-def} yields the GUP-corrected Ricci scalar 
\begin{equation}
R = -\frac{8\pi^4 h_*}{105}\,\frac{\beta T^6}{M_P^2} + \cdots.
\label{eq-R-expanded}
\end{equation}

In gravitational baryogenesis frameworks, the rate of change of the Ricci scalar with cosmic time $t$ drives an effective chemical potential $\mu_b$ given by equation (\ref{eq-mu}). Substituting the expression (\ref{eq-R-expanded}) in (\ref{eq-mu}), we obtain the baryonic chemical potential as
\begin{equation}
\mu_b = \frac{\dot{R}}{M_*^2} = -\frac{16\pi^4 h_*}{35 M_*^2}\,\frac{\beta T^5 \dot{T}}{M_P^2}.
\label{eq-mub-step1}
\end{equation}

Next, we express $\dot{T}$ in terms of the Hubble parameter $H \equiv \dot{a}/a$ and the temperature $T$. Since the temperature $T$ scales inversely with the scale factor ($T \propto a^{-1}$), we have $\frac{\dot{T}}{T} = -\frac{\dot{a}}{a} = -H$. Substituting $\dot{T} = -HT$ into~\eqref{eq-mub-step1}, we get
\begin{equation}
\mu_b = \frac{16\pi^4 h_*}{35 M_*^2}\,\frac{\beta T^6 H}{M_P^2}.
\label{eq-mub-with-H}
\end{equation}

With the expression for the radiation energy density $\rho$ from~\eqref{eq-rho}, we obtain the Hubble rate from the Friedmann equation 
\begin{equation}
H^2 = \frac{\rho}{3M_P^2} = \frac{1}{3M_P^2}\frac{\pi^2}{30}T^4 \left(g_* - \frac{40\pi^2 h_*}{7}\beta T^2 + \cdots \right),
\label{eq-Friedmann}
\end{equation}
giving 
\begin{equation}
H \simeq \sqrt{\frac{g_*}{90}}\frac{\pi T^2}{M_P},
\label{eq-H-explicit}
\end{equation}
in the regime $\beta T^2 \ll 1$.

Inserting \eqref{eq-H-explicit} in~\eqref{eq-mub-with-H}, we obtain the baryonic chemical potential
\begin{equation}
\mu_b = \sqrt{\frac{g_*}{90}}\,\frac{16\pi^5 h_*}{35 M_*^2}\,\frac{\beta T^8}{M_P^3}.
\label{eq-mub-final}
\end{equation}

\begin{table}[ht]
\centering
\begin{tabular}{lcc}
\hline
Quantity & Relative first-order correction & Deviation\\
\hline
$\rho$ & $-(40\pi^2/7)(h_*/g_*)\,\beta T^2$ & $-2.7\%$\\
$n_B$ at fixed $\mu_b$ & $-(21\pi^2/5)\,\beta T^2$ & $-1.8\%$\\
$n_\gamma$ & $-36\,[\zeta(5)/\zeta(3)]\,\beta T^2$ & $-1.4\%$\\
\hline
\end{tabular}
\caption{First-order GUP corrections for $T_D=5\times10^{15}\,\mathrm{GeV}$ and $\beta_0\simeq106$.}
\label{tab-corr}
\end{table}

Following~\eqref{eq-baryon}), we substitute (\ref{eq-mub-final}) and obtain the net baryon number density 
\begin{equation}
n_B\simeq\frac{g_bT^2}{6}\sqrt{\frac{g_*}{90}}\,\frac{16\pi^5 h_*}{35 M_*^2}\,\frac{\beta T^8}{M_P^3} \left(1-\frac{21\pi^2}{5}\,\beta T^2+\cdots\right),
\label{eq-baryon}
\end{equation}
so that
\begin{align}
n_B &= \sqrt{\frac{g_*}{90}}\,\frac{8\pi^5 g_b h_*}{105 M_*^2}\,\frac{\beta T^{10}}{M_P^3},
\label{eq-nB-expanded}
\end{align}
in the lowest contributing order of $\beta T^2$.

Dividing~\eqref{eq-nB-expanded} by~\eqref{eq-photon}, and writing $\beta= \beta_0/ M_P^2$, we obtain baryon-to-photon ratio
\begin{equation}
\eta_0(T) = \frac{n_B}{n_\gamma} = \frac{g_b}{\zeta(3)}\sqrt{\frac{g_*}{90}}\,\frac{4\pi^7 h_*}{105 M_*^2}\,\frac{\beta_0 T^7}{M_P^5},
\label{eq-eta-final1}
\end{equation}
to leading order. This expression has to be evaluated at the decoupling temperature $T=T_D$. The steep dependence $\eta_0\propto T_D^7$ reflects the fact that the mechanism is controlled by physics at a high energy scale.

After decoupling, the annihilation of the heavier species heats the photons, so that $n_B/n_\gamma$ decreases although $n_B/s$, with $s$ the entropy density, remains constant. The present value is~\cite{Kolb-Turner}
\begin{equation}
\eta_0=7.04\,\frac{n_B}{s}\bigg|_{T_D},\quad \text{with} \quad s\simeq\frac{2\pi^2}{45}\,g_*T^3,
\end{equation}
where GUP corrections to $s$ affect only higher orders. Equivalently,
\begin{equation}
\eta_0=\frac{43}{11\,g_*}\,\eta(T_D)\simeq\frac{\eta(T_D)}{27.3}.
\label{eq-eta-0}
\end{equation}
The observed value $\eta_0=6.1\times10^{-10}$~\cite{Planck-2018-VI} therefore requires $\eta(T_D)\simeq1.67\times10^{-8}$.

\begin{figure}[ht]
\centering
\includegraphics[width=0.75\textwidth]{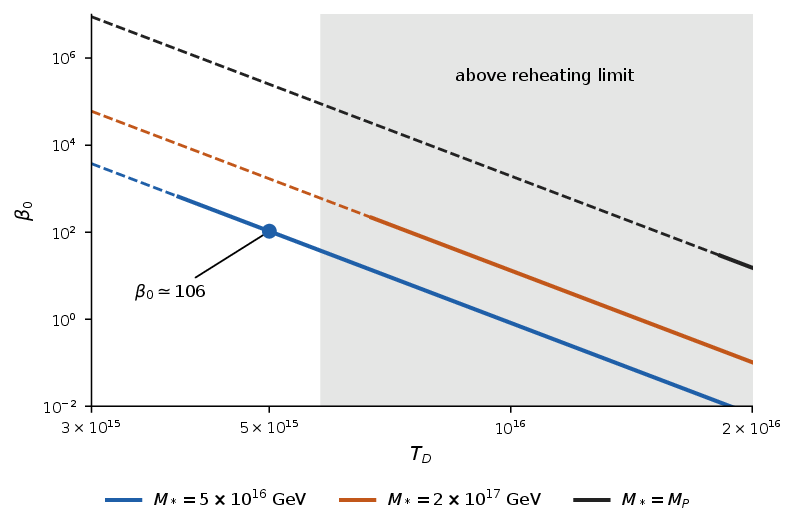}
\caption{Values of $\beta_0$ constrained by the observed value $\eta_0=6.1\times10^{-10}$ as a function of the decoupling temperature $T_D$ (in GeV), from the leading-order result including entropy dilution. Lines are solid where the
first-order correction to $\rho$ is below $10\%$ and dashed where it exceeds $10\%$. The shaded region lies above the
reheating limit $T\simeq5.8\times10^{15}\,\mathrm{GeV}$, and the dot marks $T_D=5\times10^{15}\,\mathrm{GeV}$, $M_*=5\times10^{16}\,\mathrm{GeV}$.}
\label{fig-beta}
\end{figure}

The decoupling temperature is limited from above by the reheating temperature. The non-detection of primordial gravitational waves by BICEP/Keck, combined with
Planck data, bounds the tensor-to-scalar ratio as $r<0.036$ at $95\%$ confidence~\cite{BICEP-2021}, tightening the earlier Planck
constraint~\cite{Planck-2018-X}. The inflationary Hubble rate is then
\begin{equation}
H_{\rm inf}=\pi M_P\sqrt{\frac{A_s\,r}{2}}\lesssim4.7\times10^{13}\,\mathrm{GeV},
\end{equation}
where $A_s\simeq2.1\times10^{-9}$ is the amplitude of the scalar perturbations~\cite{Planck-2018-VI}. The highest possible reheating temperature corresponds to an instantaneous conversion of the inflationary energy into radiation, $3M_P^2H_{\rm inf}^2=\pi^2g_*T_{\rm max}^4/30$, which gives
\begin{equation}
T_{\rm max}=\left(\frac{90}{\pi^2g_*}\right)^{1/4}\sqrt{H_{\rm inf}M_P}
\simeq5.8\times10^{15}\,\mathrm{GeV}.
\end{equation}
We therefore adopt $T_D=5\times10^{15}\,\mathrm{GeV}$. The cutoff $M_*$ of the effective interaction~\eqref{eq-int} may lie below the Planck scale. Taking $M_*=5\times10^{16}\,\mathrm{GeV}=10\,T_D$, equations~\eqref{eq-eta-final1}
and~\eqref{eq-eta-0}  give
\begin{equation}
\beta_0\simeq106 \quad \text{and} \quad \beta T_D^2=\beta_0\,\frac{T_D^2}{M_P^2}\simeq4.5\times10^{-4},
\end{equation}
where $M_P=(8\pi G)^{-1/2}=2.435\times10^{18}\,\mathrm{GeV}$.

The expansion is controlled by $\beta T_D^2$ multiplied by numerical coefficients that are considerably larger than unity. Table~\ref{tab-corr} shows the magnitudes of the first-order corrections at  $\beta_0=106$ and $T_D=5\times10^{15}\,\mathrm{GeV}$.

Figure~\ref{fig-beta} shows how the parameter $\beta_0$ depends on $T_D$ and $M_*$. For the cutoff mass scale   $M_*=5\times10^{16}\,\mathrm{GeV}$, a reliable range for the decoupling temperature $T_D$ exists. For larger cutoff scales $M_*$, the values of $T_D$ allowed by the reheating limit lie mostly or wholly outside the range in which the first-order result is reliable.

\section{Discussion and conclusions}
\label{sec-concl}
In this work we have investigated gravitational baryogenesis in the radiation-dominated early universe within the framework of the Generalized Uncertainty Principle. The mechanism relies on a coupling of the baryon current and the gradient of the Ricci scalar, which induces an effective chemical potential $\mu_b$ for the baryon. In an ideal radiation fluid with $w=1/3$, the Ricci scalar and hence the chemical potential vanishes, so that no baryon asymmetry is produced. Our aim was to determine whether the GUP framework inspired by quantum gravity can rectify this issue.

We adopted the GUP-modified phase-space measure that suppresses the high momentum states. Working to first order in the GUP correction ($\beta T^2$), we derived the thermodynamic quantities, such as the net baryon number density, photon number density, and the equation of state of the primordial cosmic fluid. Importantly, GUP-corrections proportional to $\beta T^2$ drives the equation-of-state parameter $w$ away from the ideal value ($w=1/3$). This departure is central in the GUP scenario of gravitational baryogenesis.

Owing to this departure, the GUP contribution survives in $R \propto (\rho-3P)$, whereas the leading contributions cancel out, giving $R\propto\beta T^6$. The resulting chemical potential scales as $\mu_b\propto\beta T^8$, and the baryonic asymmetry at decoupling goes like $\eta_0\propto\beta T_D^7$. The asymmetry is therefore generated without introducing additional matter fields or modifying the Einstein gravity.

To compare with observation, we accounted for the entropy released after decoupling, which reduces the baryon-to-photon ratio from its value at $T_D$ to its present value $\eta_0$ by a factor of about $27$. For the specific values $T_D=5\times10^{15}\,\mathrm{GeV}$ and $M_*=5\times10^{16}\,\mathrm{GeV}$, the observed value $\eta_0=6.1\times10^{-10}$ is reproduced with the GUP-parameter  $\beta_0\simeq106$, which lies well below the existing upper bounds. Moreover, the perturbative expansion of the GUP factor remains reliable at this point, since the expansion parameter is $\beta T_D^2\simeq4.5\times10^{-4}\ll1$. In addition, our graphical study demonstrates that this specific point is not an isolated choice. Instead, there exists a range of $T_D$ and $M_*$ for which the observed asymmetry can be consistently represented while the perturbative expansion remains reliable and $T_D$ respects the reheating limit. In conclusion, GUP-modified thermodynamics provides a viable route to gravitational baryogenesis in the very early phase of the universe.

\section*{Acknowledgements}
Surendra Kumar Gour is supported through a Research Fellowship from the Ministry of Education,
Government of India.

\paragraph{Competing interests:}
The authors declare that they have no competing interests.

\end{document}